%% file: main.tex
\documentclass[pdflatex,sn-nature]{sn-jnl}
\usepackage{graphicx}
\usepackage{amsmath,amssymb,amsfonts}
\usepackage{xcolor}
\usepackage{booktabs}
\usepackage{tabularx}
\usepackage{textcomp}
\newcommand{\sifigone}{1}
\newcommand{\sifigtwo}{2}

\newcommand{\sinoteexact}{1}
\newcommand{\sinoteest}{2}
\newcommand{\sinotefig}{3}
\newcommand{\sinotefive}{4}
\newcommand{\sinotebif}{5}
\newcommand{\sinotemd}{6}
\newcommand{\sinoteosc}{7}
\newcommand{\sinotesc}{8}
\newcommand{\sinotefisher}{9}
\graphicspath{{figures/}}
\input{numbers.tex}

\definecolor{revred}{RGB}{190,0,0}
\begin{document}

\title[Scale-dependent constraint geometry]{Scale-dependent constraint geometry of complex systems from snapshots}

\author[1]{\fnm{Haoda} \sur{Ren}}
\author*[2]{\fnm{Weikang} \sur{Wang}}\email{wangwk@itp.ac.cn}
\author*[1]{\fnm{Qian-Yuan} \sur{Tang}}\email{tangqy@hkbu.edu.hk}
\affil[1]{\orgdiv{Department of Physics}, \orgname{Hong Kong Baptist University}, \orgaddress{Kowloon Tong, Hong Kong SAR, \country{China}}}
\affil[2]{\orgname{Institute of Theoretical Physics, Chinese Academy of Sciences}, \orgaddress{\city{Beijing} \postcode{100190}, \country{China}}}

\abstract{Fluctuations in complex systems are anisotropic, free along certain directions and tightly constrained along others. This constraint geometry is also scale-dependent: a direction sloppy within one state can be stiff at a coarser scale. How can snapshots reveal these constraints without a known potential or dynamical model? We define normalized stiffness as one minus the ratio of directional posterior variance to blur variance. We introduce DIFFIM (diffusion Fisher information matrix), which estimates it from the learned score across scales. In a 20-dimensional bistable switch it recovers curvature across the saddle, where kernel density estimates break down. In molecular-dynamics simulations of alanine dipeptide, stiffness follows the harmonic law inside one well, while the barrier between basins stays compatible with either side across scales. In a driven oscillator model, stiffness across the cycle yields the relaxation times at known noise intensity, and the accumulation of states along it yields the distance to a bifurcation. In single-cell atlases of three developing tissues, it identifies which gene programmes are free to vary at each stage of differentiation.}

\maketitle

Complex systems typically inhabit high-dimensional state spaces, yet their fluctuations concentrate along a structured hierarchy of directions. For instance, around a molecular conformation or a cell state, a few combinations of coordinates vary appreciably. The directions of large variation are sloppy, and those along which fluctuations are tightly constrained are stiff. The same hierarchy recurs across the parameter spaces of biochemical networks, neural circuits and deep networks, where a few stiff combinations govern collective behaviour while many sloppy ones leave it largely unchanged \cite{brown2003,gutenkunst2007,machta2013,transtrum2015,panas2015,sagun2017}.

When a system is governed by a free-energy landscape, this hierarchy acquires a direct thermodynamic meaning. In this picture, the stiffness of a direction is the curvature of the free energy, and the cost of a displacement follows from that curvature. Near a free-energy minimum, a sloppy direction carries low curvature and a stiff direction high curvature, so the same displacement raises the free energy less along a sloppy direction. Between basins, the landscape can bend downwards along the direction that separates them, so the curvature turns negative and the direction is non-convex \cite{scheffer2009}. Together, stiff, sloppy and non-convex directions define the local constraint geometry.

Conventional approaches extract this geometry either from a known model or from a single global harmonic approximation to the data \cite{karplus1981,levy1984}. In state space, normal modes and soft spots rely on the Hessian of an energy function \cite{tirion1996,manning2011}, while the calculation of a non-equilibrium quasi-potential requires information about the dynamics \cite{wang2008,freidlin2012}. In parameter space, sloppiness follows from the Fisher information of a fitted model \cite{brown2003,gutenkunst2007,machta2013,transtrum2015,panas2015,sagun2017}. However, much of the data now available, from single-cell atlases to generated molecular ensembles \cite{weinreb2018,stringer2019,noe2020,lewis2025}, consists of snapshots for which neither a potential nor a dynamical model is provided. Recovering constraint geometry from such data poses two difficulties. The first is conceptual: a definition tied to one resolution leaves open how the constraint changes with scale. The second is statistical: local curvature is a second derivative of the log-density, and standard density estimators break down rapidly with dimension.

The conceptual difficulty is sharpest for the traditional global harmonic fit, which fixes a scale implicitly. A single fit returns a single global curvature for the whole ensemble, and that curvature reflects the overall spread of the data rather than the constraint around any given state. Different regions of the same ensemble can carry different constraint structures, and only a measurement resolved in scale can separate them. Coarse blurring exposes the collective structure that ties the states together; fine blurring resolves the local geometry within a state. At equilibrium the dependence on resolution is anchored by a reference that does not involve the observation: in the limit of fine resolution the small-blur scaling of the normalized stiffness returns the curvature of the free-energy landscape. Away from equilibrium there is no such anchor, and the constraint can only be reported as a function of scale. So the question becomes whether unordered snapshots can reveal which directions are constrained around a given state, and how those constraints reorganize with observation scale.

Here we define normalized stiffness without a potential and provide an approach for measuring it from snapshots. We take stiffness to be how sharply a blurred observation localizes its source. Its small-blur scaling recovers physical stiffness at equilibrium, and it remains well defined away from equilibrium. To measure it we trained a score network across scales (DIFFIM, diffusion Fisher information matrix) and read the curvature from the score Jacobian rather than differentiating a density. We test the normalized stiffness on toy models such as a five-state landscape, curved manifolds and a bistable switch in high dimensions. Across these benchmarks our method estimates the stiffness more accurately than standard estimators. We then apply it to more realistic systems for which only snapshots are available. In alanine dipeptide it recovers the stiffness hierarchy from bonds to backbone torsions without using the force field. In a driven oscillator it reads the control parameter from static states. In developing tissues it shows which gene programmes are free and how they shift across stages.

\section*{Results}

\subsection*{Directional stiffness from a blurred observation}
\begin{figure}[p]
\centering
\includegraphics[width=0.78\textwidth]{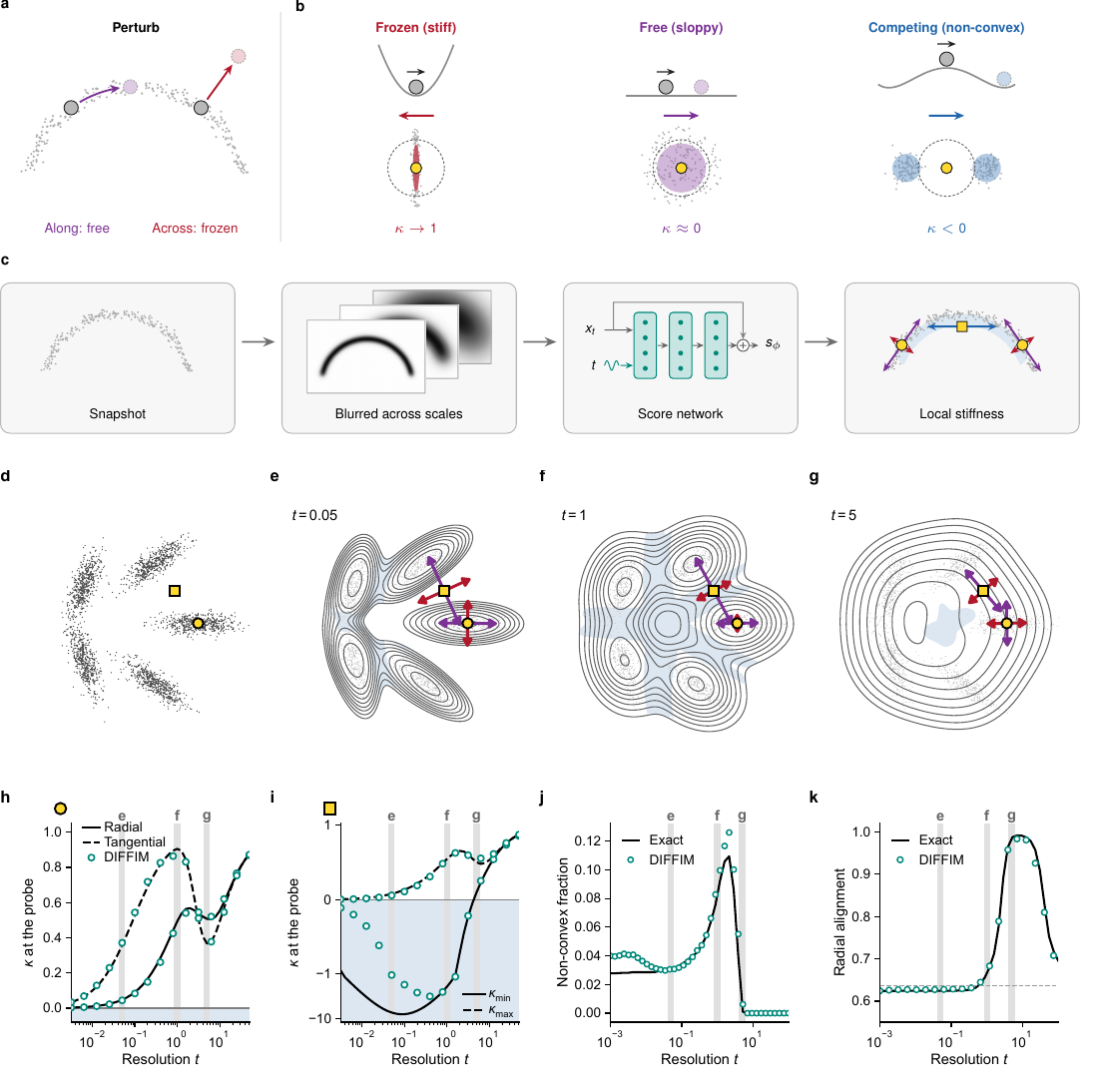}
\caption{\textbf{A potential-free measurement of stiffness, defined at every resolution.}
\textbf{a}, At a point on the manifold, a tangential displacement follows the observed states and a transverse displacement leaves the manifold.
\textbf{b}, Top, a schematic potential or constraint for each case. Bottom, possible sources (shading) for a blurred observation (yellow), compared with the blur (dashed circle). A narrower spread is frozen (stiff, $\kappa\to1$); a matching spread is free (sloppy, $\kappa\approx0$); and a wider spread here reflects competing sources (non-convex, $\kappa<0$).
\textbf{c}, The measurement applied to a snapshot: the samples of an arch (left), the same samples blurred across scales, a time-conditioned score network trained to reproduce that blur, and the local stiffness obtained by differentiating the network. The four steps are labelled below the panels.
\textbf{d}, The snapshot of five elongated states and the two probes.
\textbf{e--g}, Maps at three resolutions $t=0.05$, $1$ and $5$. Red and purple double arrows are the stiffest and sloppiest directions at the probes, drawn along the eigenvectors of $S$ with half-length proportional to the spread of the compatible sources. Grey lines are contours of $-\log p_t$ and light blue marks the region of negative minimum curvature. At fine resolution each state is a separate object, free along its long axis and stiff across it; as resolution coarsens the gaps between states turn non-convex and then vanish, the states merge into a ring, and the radial direction that was free inside a state becomes the constraint of the ring.
\textbf{h}, Normalized stiffness at the circle probe across resolutions, along the radial and the tangential direction. The two curves cross, and the stiffest direction switches from tangential to radial.
\textbf{i}, Normalized stiffness at the square probe across resolutions: the smallest and largest eigenvalue of $tS$, plotted as $\kappa_{\min}$ (solid) and $\kappa_{\max}$ (dashed). The landscape is non-convex from the finest resolution, as at the saddle between two states, and turns convex once the states merge.
\textbf{j}, Fraction of the snapshot that lies in a region of negative curvature, across resolutions. It grows as the states begin to merge and vanishes at coarse resolution.
\textbf{k}, Alignment of the stiff direction with the radius; the dashed line is $2/\pi$, the value expected for random directions in the plane, so values above $2/\pi$ track the switch to radial confinement as the states merge into a ring.
Lines, exact; circles and dots, DIFFIM; grey bands, the resolutions of e--g.}
\label{fig:1}
\end{figure}

In classical mechanics, the stiffness of a direction is the curvature of a potential. Near a stable state, a displacement along a stiff direction raises the potential energy more than the same displacement along a sloppy one. Between two states, the landscape bends downward along the direction that separates them (Fig.~\ref{fig:1}a,b). Stiffness is therefore a property of the response.

Snapshots provide states without a potential, so the stiffness should be read from the spread of states that could produce an observation. As in classical mechanics, a direction of high curvature confines the states, whereas a direction of low curvature leaves them free. For a blurred snapshot, the states consistent with a fixed observation distribute themselves accordingly. Along a stiff direction their spread is much narrower than the blur; along a sloppy direction it matches the blur. Between separated states, a single blurred observation is compatible with sources from either state, and their spread along the separating direction exceeds the blur (Fig.~\ref{fig:1}b).

We observe a state $X_0$ blurred by a Gaussian kernel of variance $t$. Tweedie's identity relates the posterior covariance of the source to the curvature $S(x,t)=-\nabla_x^2\log p_t(x)$ of the blurred distribution \cite{efron2011}. This yields the normalized stiffness along a direction. Along an eigenvector of $S$ with eigenvalue $\lambda_i$ it takes the form (Fig.~\ref{fig:1}c):
\begin{equation}
\kappa_i=t\lambda_i=1-\frac{\mathrm{Cov}_i[X_0\mid X_t=x]}{t}
\label{eq:kappa}
\end{equation}
The normalized stiffness satisfies $\kappa_i\le 1$: it tends to $1$ when the posterior variance is small relative to $t$, is zero when the posterior variance matches $t$, and becomes negative when the posterior variance exceeds $t$. The local matrix $S(x,t)$ is the observed information, whose expectation $\mathbb{E}_{p_t}[S]$ is the positive-semidefinite Fisher information matrix of the translation family, so it can measure how sharply the observation locates the source. Along any unit direction u, $\kappa_u=t\,u^\top Su$ is negative when the posterior variance along $u$ exceeds $t$. Thus $\kappa_{\min}(x,t)<0$ identifies a non-convex region. Such regions can occur between states or on the concave side of a curved manifold (Extended Data Fig.~\ref{fig:ed2}).

Thus a constraint is defined relative to the resolution. Any direction appears stiff when its fluctuations fall below the blur, and turns sloppy at a finer blur. The ensemble therefore can carry a hierarchy of constraints. At thermal equilibrium the normalized stiffness is anchored to the physical stiffness. For small $t$ it takes the form
\begin{equation}
\kappa_i\simeq\frac{t}{k_BT}\,k_i,
\label{eq:anchor}
\end{equation}
Here $k_i$ is the corresponding directional curvature of the potential of mean force (Methods). A harmonic coordinate of thermal variance $\sigma^2=k_BT/k$ takes $\kappa=t/(\sigma^2+t)$ at every resolution, so the constraint emerges once the blur exceeds its fluctuations.

We tested how the normalized stiffness changes with resolution on five elongated states arranged on a pentagon (Fig.~\ref{fig:1}d--g). Its normalized stiffness is known exactly at every resolution. At fine resolution each state is a separate object, free along its long axis and stiff across it. Neighbouring states are separated by non-convex gaps. As the resolution coarsens the states merge into a ring and the gaps vanish. The radial direction switches from being free inside each state to confining the ring as a whole. Non-convex regions thus span a window of resolutions, appearing while the states are separate and disappearing once they merge. DIFFIM recovers the sign of the exact values across these transitions, and underestimates their magnitude where samples are sparse (Fig.~\ref{fig:1}h--k). Within a state, the stiff direction remains coherent up to the point where that state merges with its neighbour (Extended Data Fig.~\ref{fig:ed1}c), and the loss of local anisotropy marks the approach to merging (Extended Data Fig.~\ref{fig:ed1}d).

\subsection*{Recovering curvature across a saddle in high dimensions}
To test how nuisance coordinates affect curvature estimation, we embedded a two-variable toggle switch \cite{gardner2000} in up to 18 independent Gaussian coordinates. At each dimension the ground truth combines the numerical solution of the stationary Fokker--Planck equation for the switch with the known Gaussian factors. The ground truth curvature along the transition path stays independent of the ambient dimension, so any change in the estimated profile reflects the effect of the appended coordinates on the estimator (Methods).

\begin{figure}[p]
\centering
\includegraphics[width=\textwidth]{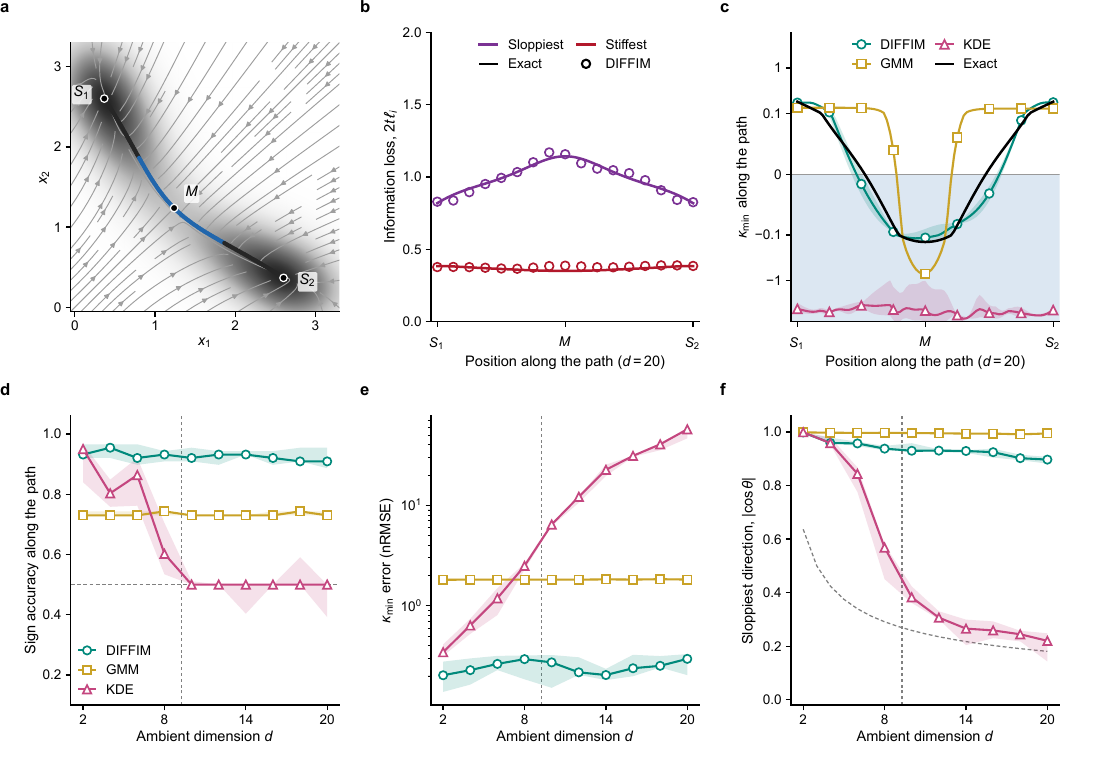}
\caption{\textbf{Curvature sign across dimensions in a bistable switch.}
The switch has two stable states, $S_1$ and $S_2$, separated by a saddle $M$. Curves labelled \emph{Exact} use the numerical Fokker--Planck reference.
\textbf{a}, Stationary density of the switch (grey), its drift (stream lines) and the transition path; the path is shaded blue where the smallest normalized stiffness is negative, that is where an observation is compatible with states in either basin. Dots mark the stable states and the saddle.
\textbf{b}, Rate at which information about the source is lost as resolution coarsens, per direction, along the path. Loss is largest along the path at the saddle and small across it, so the direction that carries the transition is the one that first turns unresolvable.
\textbf{c}, Smallest normalized stiffness along the path when 18 independent coordinates are appended; the mean over seeds is shown with its s.d. The appended coordinates are irrelevant to the transition, so the curve tests the estimator rather than the system.
\textbf{d--f}, The sloppiest mode tested as the surrounding dimension grows, for DIFFIM and for a kernel density estimate and a Gaussian mixture fitted to the same samples. Each estimator targets the same smoothed density, so the three numbers differ only in how the curvature is obtained.
\textbf{d}, Balanced accuracy of curvature sign along the path. The panel shows the fraction of the path on which the smallest normalized stiffness carries the correct sign, counted separately over the convex and the non-convex stretches and then averaged. Chance is $1/2$.
\textbf{e}, Root-mean-square difference from the reference profile, divided by the spread of that profile across the path. The number is therefore a fraction of the true contrast. A value of one corresponds to an error as large as the effect being measured, and a value of zero to exact agreement.
\textbf{f}, Agreement between the sloppiest eigenvector and the path tangent, measured by the mean absolute cosine, with $1$ for perfect alignment. The cosine is taken in all $d$ dimensions, between the unit eigenvector and the path tangent in the switch plane. The dashed curve shows the expectation for a random direction, which falls from $2/\pi$ at $d=2$. The horizontal dashed line in d marks chance, and the vertical dotted line in d--f marks where the kernel estimate loses the sign.}
\label{fig:2}
\end{figure}

Along the transition path, the negative log-density is locally convex near each stable state. Around the saddle, the path crosses a non-convex region where an observation could have come from either basin (Fig.~\ref{fig:2}a). Each state and direction contributes to the ensemble information-loss rate through $\ell_i=(1-\kappa_i)/(2t)$ (Supplementary Note~\sinoteexact{} and Extended Data Fig.~\ref{fig:ed1}a). Along the path this contribution peaks at the saddle and exceeds that of a free direction, whereas across the path it stays low throughout (Fig.~\ref{fig:2}b).

Relative to this ground truth, DIFFIM recovers the curvature profile along the path in 20 dimensions, including the change of sign on both sides of the saddle (Fig.~\ref{fig:2}c). By contrast, two standard density estimators fail under the same comparison. A Gaussian mixture model (GMM) flattens curvature within each component and exaggerates it at their boundaries, while a kernel density estimate (KDE) returns strongly negative values. DIFFIM preserves the sign, magnitude and direction of the curvature as the number of appended coordinates increases. Between $D=2$ and $D=20$ its balanced sign accuracy stays within \togSignDiffimLow--\togSignDiffimHigh\% (Fig.~\ref{fig:2}d). The KDE starts at \togSignKdeLow\% and falls to \togSignKdeChance\% at $D=10$, whereas the GMM remains near \togSignGmm\% at every dimension (Fig.~\ref{fig:2}d). This breakdown occurs at the estimated transition dimension of the kernel, $d^\ast\approx\togDstar$ (Supplementary Note~\sinoteest), and the GMM preserves the direction while losing accuracy in sign and magnitude (Fig.~\ref{fig:2}e,f). The effective sample size of the kernel scales as $n_{\mathrm{eff}}(2)\rho^{d^\ast-2}=d^\ast$ (Supplementary Note~\sinoteest), so the dimension it can reach grows only logarithmically with the number of states.

\subsection*{Molecular stiffness from trajectories without a force field}
At thermal equilibrium, Eq.~\eqref{eq:anchor} ties the normalized stiffness to the physical stiffness. To test this relationship, we trained our DIFFIM framework on the Cartesian coordinates of the ten heavy atoms of alanine dipeptide from molecular-dynamics trajectories \cite{wehmeyer2018}. In the small-blur limit, their equilibrium density yields the stiffness of the heavy-atom potential of mean force.

\begin{figure}[p]
\centering
\includegraphics[width=\textwidth]{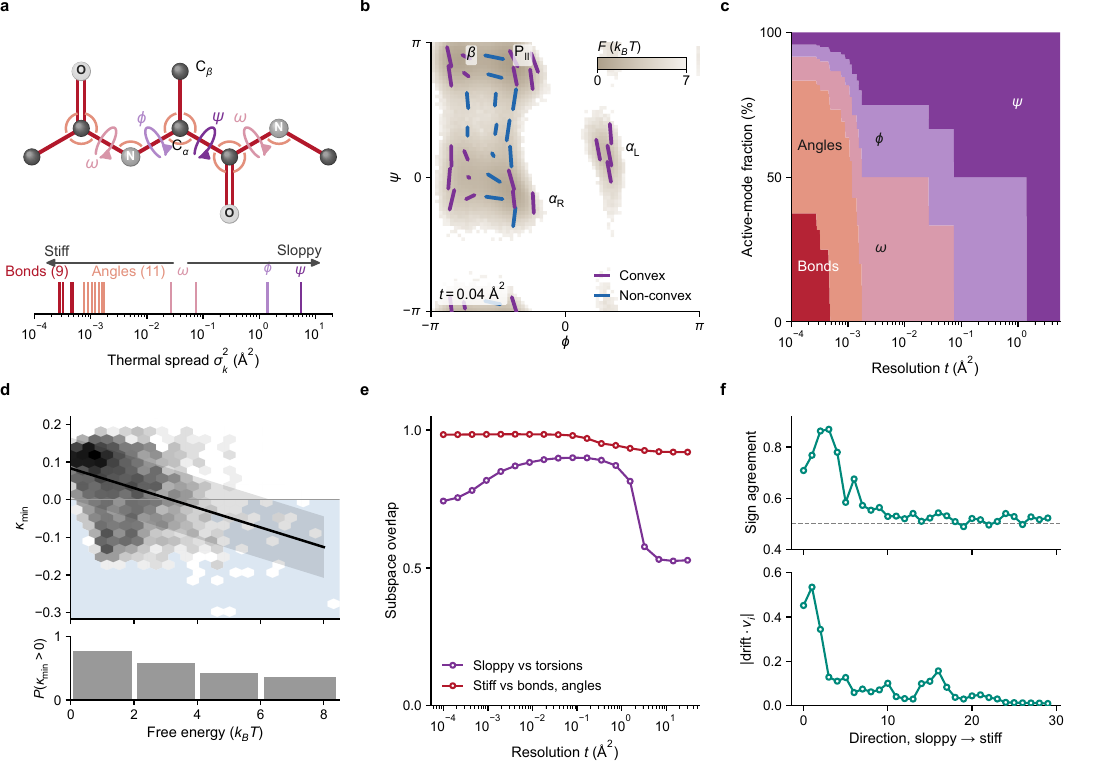}
\caption{\textbf{Molecular stiffness without a force field.}
Only the heavy-atom positions of alanine dipeptide enter.
\textbf{a}, The molecule, with the ten heavy atoms and the internal coordinates ordered by chemistry: the nine bonds, eleven angles, two peptide torsions ($\omega$), and the backbone torsions $\phi$ and $\psi$. Below, the thermal spread of each coordinate on a logarithmic axis, with the same ordering, so that the five decades from bonds to backbone torsions can be read directly.
\textbf{b}, Ramachandran plane at $t=0.04$~\AA$^2$: free energy of the trajectory as contours, and the projection of the sloppiest direction on the $(\phi,\psi)$ plane. The direction is drawn in purple where most frames are convex along it and in blue where most are non-convex, which happens on the slopes and in the channel between the extended and helical basins.
\textbf{c}, Active-mode fraction against resolution: the share of each chemical class among the internal coordinates whose thermal spread $\sigma_k^2$ exceeds the blur $t$. The classes freeze in order of their thermal spread, from bonds to backbone torsions.
\textbf{d}, Smallest normalized stiffness of each frame against the free energy of its bin, with a least-squares line; below, the fraction of frames that are convex in each free-energy bin. Higher-free-energy bins show lower minimum stiffness and fewer convex frames. Non-convex frames concentrate where the basins meet.
\textbf{e}, Subspace overlap against resolution: what fraction of the sloppiest direction lies in the span of the torsion tangents, and what fraction of the stiffest direction lies in the span of the bond and angle gradients. Over a wide window of resolutions the sloppiest directions are the backbone rotations and the stiffest are the bond and angle deformations.
\textbf{f}, Empirical drift and its agreement with the learned score along the eigenvectors of $S$, ordered from sloppy to stiff. For each frame the displacement over a lag is averaged over its nearest frames to obtain an empirical drift. Top, fraction of frames in which the projected drift and score have the same sign. The dashed line marks chance ($0.5$). Bottom, magnitude of the empirical drift projected onto each eigenvector.
}
\label{fig:3}
\end{figure}

We find that DIFFIM recovers the hierarchy of molecular stiffness. The thermal spreads of the 24 internal coordinates span five decades, ordered by chemistry from bonds to angles, peptide torsions and backbone torsions (Fig.~\ref{fig:3}a). These spreads alone determine the order in which free coordinates are lost as the blur increases, from bonds through angles and peptide torsions to backbone torsions (Fig.~\ref{fig:3}c). The number of sloppy directions that DIFFIM estimates matches the predicted sequence across resolutions (Extended Data Fig.~\ref{fig:ed3}d). For fluctuations within a single well, the harmonic law $\kappa=t/(\sigma_k^2+t)$ defines the reference prediction. Once the resolution is scaled by the thermal variance of each coordinate, bonds, angles and the two peptide torsions $\omega$ conform to this law, collapsing onto a single curve (Extended Data Fig.~\ref{fig:ed3}c). The backbone torsions $\phi$ and $\psi$ behave differently, and their departure from the harmonic law reflects the conformational landscape (Fig.~\ref{fig:3}b). Across a wide range of resolutions the sloppiest directions are therefore carried by backbone rotations, and the stiffest by bond and angle deformations (Fig.~\ref{fig:3}e).

On the Ramachandran plane, the sloppiest direction follows the basins. Along this direction, non-convex frames concentrate on the slopes of the basins and in the channel connecting the extended and helical basins (Fig.~\ref{fig:3}b). They account for \mdNegSlope\% of the frames there, against \mdNegBasin\% inside the basins. Higher free energy is associated with a lower minimum normalized stiffness ($r=\mdDecR$, $p<10^{\mdDecLogP}$) and a smaller fraction of convex frames (Fig.~\ref{fig:3}d). In the most populated basin the normalized stiffness rises smoothly with resolution, following the single-well law of Eq.~\eqref{eq:anchor}. By contrast, on the saddle towards the helical basin it remains negative over two decades of resolution (Extended Data Fig.~\ref{fig:ed3}a,b).

We compared the trajectory drift with the learned score along each eigenvector. For equilibrium overdamped dynamics with constant isotropic mobility, the drift points up the density gradient; the mean displacement is largest along the sloppiest directions, where its sign predominantly agrees with the projected score, whereas along the stiffest direction sign agreement is close to chance (Fig.~\ref{fig:3}f). 

\subsection*{A stationary ensemble encodes parameters of the dynamics under a specified model}
Away from equilibrium, drift and the density gradient can decouple \cite{harada2005,wang2008,freidlin2012}. To test whether the normalized stiffness can extract dynamical parameters from a stationary ensemble, we employed a noisy oscillator that approaches a saddle-node bifurcation on a cycle \cite{strogatz2015}. This slow-fast model separates a slow phase from fast modes. The slow phase describes motion around the cycle and slows near the bottleneck, while the 21 fast modes relax towards the cycle on distinct time scales. We trained DIFFIM only on states drawn from the stationary ensemble, then compared the inferred relaxation times with this known spectrum (Supplementary Note~\sinoteosc).

\begin{figure}[p]
\centering
\includegraphics[width=\textwidth]{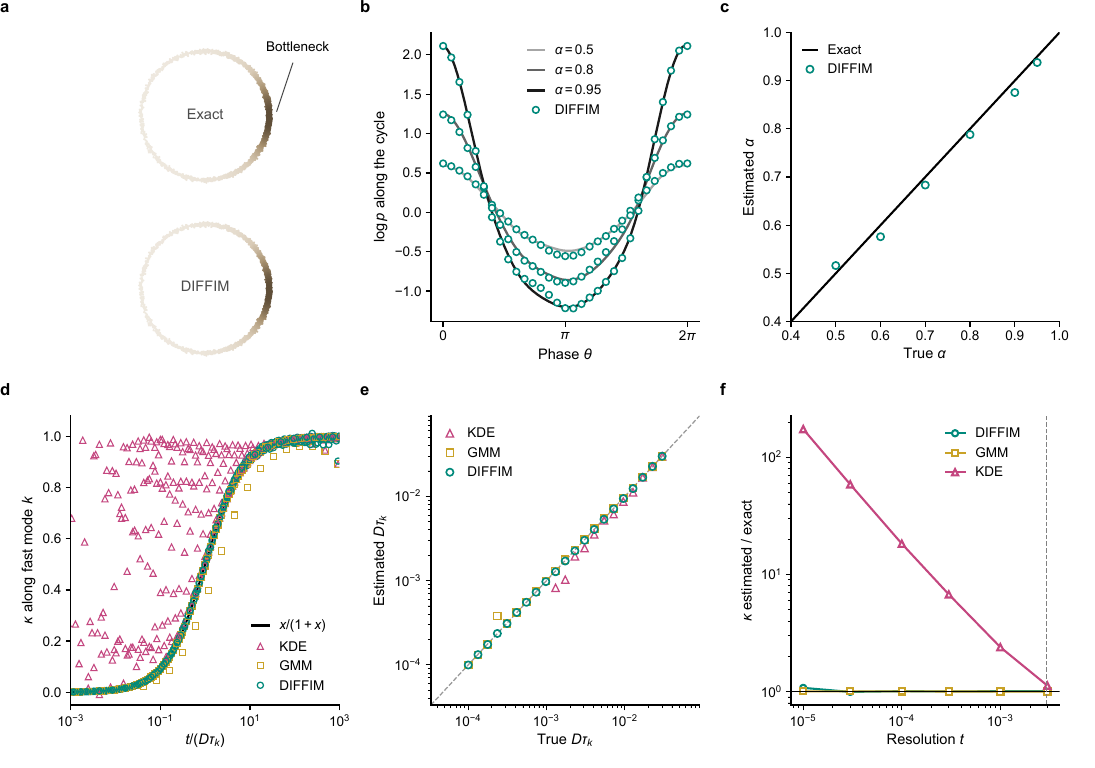}
\caption{\textbf{Parameters of non-equilibrium dynamics from a stationary ensemble.}
DIFFIM estimates the density of stationary samples. Panel c fits a parameter of the oscillator model, and panels d and e draw on the variances of the fast modes.
\textbf{a}, Observed states near a saddle-node bifurcation on the cycle, coloured by the density along the cycle; the bottleneck is marked.
\textbf{b}, Log-density along the cycle for three values of the control parameter $\alpha$, with the exact profile alongside. States accumulate where the flow slows, so the profile sharpens at the bottleneck as $\alpha$ approaches the bifurcation at $\alpha=1$.
\textbf{c}, $\alpha$ obtained by fitting the stationary phase density of the oscillator model to the profile read from the score.
\textbf{d}, Normalized stiffness along each of the 21 fast modes against $t/(D\tau_k)$, where $\tau_k$ is the relaxation time of that mode and $D$ the noise intensity. All modes collapse onto the same curve, as a mode in local equilibrium predicts. They reach the curve at different resolutions, since their relaxation times differ.
\textbf{e}, Stationary variance $D\tau_k$ recovered by DIFFIM, with KDE and GMM applied to the same samples. DIFFIM and the GMM lie close to the diagonal; the KDE is biased high at the smallest variances. Below the spacing between samples the KDE fails outright, while DIFFIM and the GMM remain accurate (f).
\textbf{f}, Ratio of the estimated to the exact normalized stiffness below the spacing between samples, comparing DIFFIM, KDE and the 10-component GMM of d and e.
Reference lines in b--f show exact values. Circles denote DIFFIM.}
\label{fig:4}
\end{figure}

The recovered phase-density profile matches the exact profile (Fig.~\ref{fig:4}a,b), with a correlation coefficient of \oscPhaseCorrOne{} at $t=0.01$ and \oscPhaseCorrTwo{} at $t=0.03$, and states accumulate where the flow slows down. Along the tangential direction the normalized stiffness rises from \oscTanKappaLow{} to \oscTanKappaHigh{} across the cycle, following the exact values throughout (Fig.~\ref{fig:4}a). Here $\alpha$ is the control parameter that drives the oscillator towards a saddle-node bifurcation at $\alpha=1$ (Methods). As it approaches that point, the phase density sharpens near the bottleneck (Fig.~\ref{fig:4}b). Fitting the model's stationary phase density to the recovered profiles at $t=0.1$ yields $\alpha$ with a median relative error of \oscAlphaErrRelMed\% across the six conditions (Fig.~\ref{fig:4}c).

In local equilibrium, the variance of each fast mode is $D\tau_k$, where $\tau_k$ is its relaxation time and $D$ the noise intensity, so the normalized stiffness takes the form $t/(D\tau_k+t)$. All 21 modes collapse onto this law over six decades of resolution (Fig.~\ref{fig:4}d). Each mode yields its $D\tau_k$ with a median error of \oscRecErrDiffim\% (Fig.~\ref{fig:4}e), and the modes freeze in the order of their relaxation times (Extended Data Fig.~\ref{fig:ed4}c). The number of sloppy directions falls from \oscDeffMax{} to \oscDeffMin{} as the resolution increases, and DIFFIM follows this count point by point (Fig.~\ref{fig:4}d).

Above the spacing between samples, DIFFIM, KDE and the GMM agree with the exact stiffness. Below it, the KDE departs and grows steeply, reaching a factor of \oscRatioKdeWorst{} at the finest scale (Fig.~\ref{fig:4}f). DIFFIM stays within a factor of \oscRatioDiffimWorst{} throughout, and the GMM likewise remains accurate.

\subsection*{Different gene programmes are free to vary at successive stages of differentiation}
\begin{figure}[p]
\centering
\includegraphics[width=\textwidth]{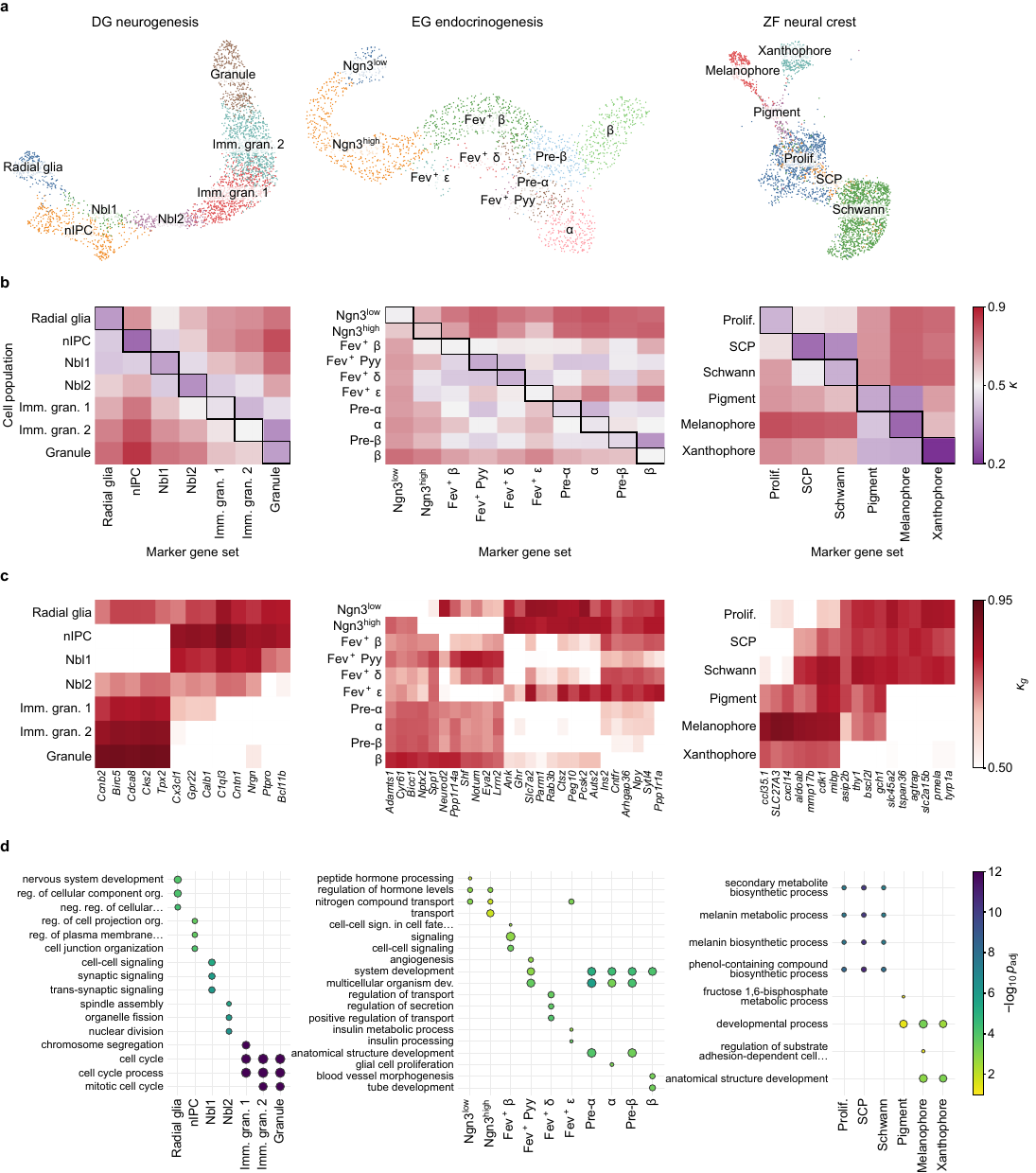}
\caption{\textbf{Free and clamped gene programmes in developing tissues.} Columns, dentate gyrus (DG), pancreatic endocrinogenesis (EG) and zebrafish neural crest (ZF). Programme values use snapshots without fitting a lineage model.
\textbf{a}, Cell populations of each atlas in the plane of the measured geometry, one colour per annotated population and named in lineage order.
\textbf{b}, Programme matrix: mean stiffness $\kappa$ of the 20-gene marker set of each population (columns) evaluated in every cell population (rows). Every population is sloppy along its own markers and along those of the next stage, giving a band that follows differentiation. Away from the band the programmes are clamped, namely the markers of stages already left and of stages not yet reached.
\textbf{c}, Genes with the largest single-gene normalized stiffness $\kappa_g$ in each population, in lineage order. Genes are ranked by median directional stiffness within each population.
\textbf{d}, Biological processes (GO:BP) enriched among the 30 most clamped genes of each population, most significant terms per population; size, number of genes in the term; colour, $-\log_{10}p_{\rm adj}$ (Supplementary Note~\sinotesc). The terms summarize the functions of the highest-stiffness genes.}
\label{fig:5}
\end{figure}

To examine how constraints change across stages of differentiation, we applied normalized stiffness to three single-cell atlases spanning neurogenesis in the dentate gyrus (DG), pancreatic endocrinogenesis (EG) and the zebrafish neural crest (ZF) \cite{hochgerner2018,bastidasponce2019,saunders2019} (Fig.~\ref{fig:5}a). For each atlas we compared annotated populations along shared gene directions at the sampling resolution $t^\ast$ (Methods).

For each annotated population we identified 20 marker genes and averaged their directional stiffness within that population (Fig.~\ref{fig:5}b). The resulting matrix reveals a band of low directional stiffness that extends along the markers of each population and of the next developmental stage, while the remaining marker sets show high directional stiffness. Marker sets outside the band appear clamped, their genes carrying high local stiffness in the retained expression space. Such clamped sets also include markers of earlier and of later stages.

In DG and EG, the sloppiest direction of a maturing population aligns with its RNA velocity (Extended Data Fig.~\ref{fig:ed6}a,b). The alignment varies across populations and is strongest where a population sits mid-lineage, reaching $|\cos| = 0.77$ for immature granule cells in DG and $0.55$ for beta cells in EG.

We find that the stiffness of a gene reflects the activity of its programme rather than its expression level. Along the lineage, each gene shows low stiffness while its programme is active and high stiffness once its detected expression falls to zero (Extended Data Fig.~\ref{fig:ed7}c), so the same gene can be free in one population and clamped in its neighbour. For instance, in DG the intermediate progenitors and the granule cells exhibit opposite stiffness patterns for the same two marker genes (Extended Data Fig.~\ref{fig:ed7}a,b). In addition, in each atlas 80--92\% of the genes analysed are stiffer in cells with zero detected expression than in cells with detected expression (Extended Data Fig.~\ref{fig:ed7}d). The asymmetry survives perturbation of the exact zeros by small random noise before standardization (Supplementary Note~\sinotesc). In each population, the genes with the largest $\kappa_g$ form blocks shared by consecutive stages (Fig.~\ref{fig:5}c). The most clamped genes differ between atlases. In DG, cell-cycle and chromosome-segregation genes show the highest stiffness, losing detected expression as neurons mature and appearing clamped from late neuroblasts to mature granule cells. In EG, insulin-processing genes including Nkx6-1 and Nkx6-2 show high stiffness in early endocrine progenitors. In ZF, pigmentation genes including mitfa and tyrp1b show high stiffness in the pigment lineage. The enriched biological processes follow the same partition, cell-cycle terms in DG, peptide-hormone processing in EG and melanin biosynthesis in ZF (Fig.~\ref{fig:5}d).

We projected RNA velocity onto the sloppiest direction in DG and EG (Extended Data Fig.~\ref{fig:ed8}a,b). The projection points towards higher density for one set of populations and towards lower density for another. In DG the fraction of cells climbing rises from about 60\% in radial glia and nIPC to about 96\% in Nb2 and about 98\% in immature granule cell 1 (Extended Data Fig.~\ref{fig:ed8}c). In EG the fraction spans about 7\% in Ngn3-high cells to about 75\% in pre-alpha cells. In ZF, where no velocity estimate is available, the sloppiest direction aligns with the fate axis across pigment, melanophore and xanthophore populations (Extended Data Fig.~\ref{fig:ed6}e). A direction that permits fluctuations is therefore compatible with motion in either direction, and which direction dominates varies between populations.

\section*{Discussion}
A direction that is free within an individual state can become stiff at the scale of the collective structure (Supplementary Table~1). Normalized stiffness captures this change and, at a common resolution, reveals which constraints differ between states. At thermal equilibrium, $k_BT\,S(x,t)$ approaches the Hessian of the potential of mean force of the observed coordinates as $t$ tends to zero. For a harmonic coordinate, the same stiffness governs its thermal variance and its mechanical susceptibility through the equilibrium fluctuation--dissipation relation. In a non-equilibrium steady state, the stationary distribution describes fluctuations around the occupied states, and a quasi-potential characterizes the probability cost of large fluctuations in the weak-noise limit \cite{wang2008,freidlin2012,harada2005}. Constraint geometry identifies low-stiffness directions and non-convex regions, while the direction of motion requires dynamical information. In the oscillator model, the phase-density profile identifies the control parameter, and the transverse variances give the relaxation times when the noise intensity is known. With the local drift, the circulating probability current becomes visible, pointing up the density gradient before the bottleneck and down it after (Extended Data Fig.~\ref{fig:ed4}a,b). Adding noise to the oscillator velocities attenuates the along-cycle climbing signal more strongly than the transverse restoring signal (Extended Data Fig.~\ref{fig:ed8}d). In the three bifurcation normal forms, DIFFIM tracks the stationary points of the blurred density, including non-convex branches (Extended Data Fig.~\ref{fig:ed5}a--c). Near a fixed-point bifurcation, the curvature softens along one direction for pitchfork and saddle-node bifurcations and along two directions for a Hopf bifurcation (Extended Data Fig.~\ref{fig:ed5}d--f, Supplementary Note~\sinotebif). Static stiffness thus provides a snapshot-based analogue of critical slowing down \cite{scheffer2009}.

In developing tissues, normalized stiffness identifies the sloppiest axis around a cell, and RNA velocity estimates which way cells move along it. Velocity is estimated from unspliced and spliced counts independently of the fitted density \cite{lamanno2018,bergen2020}. The sloppiest direction aligns with developmental axes across resolutions, and both the direction and the gene sets it selects are reproducible across random seeds and disjoint halves of the cells (Extended Data Fig.~\ref{fig:ed6}c--f). Cells can move towards either higher or lower density along a low-stiffness axis, depending on the population. Together, the two measurements give Waddington's developmental landscape \cite{waddington1957} a cell-resolved curvature and a local direction of motion that complement trajectory inference \cite{qiu2022,schiebinger2019,weinreb2018}.

Normal-mode analysis and soft-spot detection obtain local curvature from an explicit energy function \cite{tirion1996,manning2011}. Quasiharmonic analysis estimates effective force constants from the covariance of a trajectory \cite{karplus1981,levy1984}, and essential dynamics extracts collective motions from the same global covariance structure \cite{amadei1993}. A single covariance matrix averages over differences between basins and cannot identify where a direction becomes non-convex. The Gaussian mixture captures the oscillator's locally Gaussian transverse fluctuations (Fig.~\ref{fig:4}e,f). In the bistable switch, the two-component mixture recovers the transition direction more reliably than the sign and magnitude of the curvature (Fig.~\ref{fig:2}d--f). DIFFIM obtains local curvature at each resolution from the Jacobian of the learned score. Diffusion-based methods have also mapped parameter manifolds compatible with a target behaviour by sampling the parameters of a known model \cite{zhang2026viable}. DIFFIM operates in the space of observed states, with a connection to parameter-space sloppiness through the relation between state fluctuations and parameter Fisher information \cite{machta2013,transtrum2015} (Supplementary Note~\sinotefisher). Previous studies have used derivatives of denoisers to estimate restoration uncertainty, higher-order score statistics, manifold dimension and generative phase transitions \cite{meng2021,manor2024,stanczuk2024,kadkhodaie2024,ventura2025,raya2023,biroli2024}. Here the posterior covariance identity assigns the score Jacobian a directional stiffness interpretation, with a quantitative reference in the equilibrium curvature of the potential of mean force.

Three limitations bound these estimates. Firstly, curvature at scales below the local sample spacing requires independent validation (Methods). Secondly, at coarse resolution the geometry itself sets an upper bound on non-convexity, since negative curvature disappears once $t>\Delta^2/4$ with $\Delta$ the diameter of the data distribution (Methods). Finally, gene directions are projected into a retained expression space, so a projected direction can combine several modes of variation (Supplementary Note~\sinotesc).

Large ensembles from experiments and generative models make it possible to compare how constraints change under perturbation. In protein conformational ensembles \cite{watson2023,abramson2024}, comparison before and after ligand binding or mutation can identify which motions become stiffer or softer, both within individual basins and at coarser scales where the basins form a collective structure. In single-cell perturbation atlases \cite{replogle2022}, the same gene programmes can be compared across conditions to identify which perturbations constrain programmes normally free to vary during differentiation. Neural population recordings \cite{gallego2017,azeglio2026} and systems approaching a critical transition \cite{scheffer2009} provide further settings in which to track the softening of collective modes. Controlling a complex system often requires selectively altering constraints at specific scales, and comparing normalized stiffness across conditions makes this scale selectivity directly measurable from snapshots.

\section*{Methods}

Sample requirements and the limits of the estimate are described in Supplementary Note~\sinotesc.

\subsection*{Estimating stiffness with a diffusion model}
Estimating curvature by differentiating a fitted log-density twice amplifies sampling error. DIFFIM learns the score directly and differentiates it once to obtain local curvature. Score estimation can exploit low-dimensional structure in high-dimensional data \cite{yakovlev2026}.

The blurred observations are $X_t=X_0+\sqrt t\,\epsilon$, with $\epsilon$ a standard normal and $\log t$ uniform in $[\log t_{\min},\log t_{\max}]$, so one training covers the whole range of resolutions. A time-conditioned network $s_\phi$ was trained by denoising score matching \cite{vincent2011}. It predicts the noise that was added to each observation, and its loss is weighted by the variance of that noise,
\begin{equation}
\mathcal L=\mathbb E_{t,x_0,\epsilon}\bigl[t\,\|s_\phi(x_0+\sqrt t\,\epsilon,t)+\epsilon/\sqrt t\|^2\bigr].
\label{eq:dsm}
\end{equation}
Its minimizer is the score $s_t(x)=\nabla_x\log p_t(x)$. The negative Jacobian $S(x,t)=-\nabla_x s_t(x)$ is the local curvature of the blurred log-density, known as the observed Fisher information. Averaged over the blurred distribution, this quantity yields the Fisher information matrix, $\mathbb E_{p_t}[S(X_t,t)]=\mathbb E_{p_t}[s_t s_t^\top]$ (Supplementary Note~\sinoteexact). Training once yields $S$ across the whole scale axis. $S$ was evaluated as the symmetric part of the network Jacobian, $S=-\tfrac12(J+J^\top)$, since the exact score Jacobian is symmetric. For an exact score the antisymmetric part vanishes, so its norm measures how far the learned field is from a gradient.

Tweedie's formula gives $S(x,t)$ a potential-free meaning by linking the score to posterior source uncertainty:
\begin{equation}
\mathbb E[X_0\mid X_t=x]=x+t\,s_t(x).
\label{eq:tweedie0}
\end{equation}
Differentiating with respect to $x$ gives $\nabla_x\mathbb E[X_0\mid X_t=x]=I-t\,S(x,t)$, and since $\nabla_x\mathbb E[X_0\mid X_t=x]=\mathrm{Cov}[X_0\mid X_t=x]/t$ (Supplementary Note~\sinoteexact), we obtained
\begin{equation}
\mathrm{Cov}[X_0\mid X_t=x]=t\,(I-t\,S(x,t)).
\label{eq:tweedie}
\end{equation}
The curvature therefore determines how widely the sources of one observation are spread, and normalizing that spread by the blur gives the normalized stiffness
\begin{equation}
\kappa(x,t)=I-\frac{\mathrm{Cov}[X_0\mid X_t=x]}{t}=t\,S(x,t),
\label{eq:kappacov}
\end{equation}
The covariance is positive semidefinite, so each eigenvalue of the normalized stiffness satisfies $\kappa_i\le1$. The normalized stiffness is dimensionless and falls below $0$ where the landscape is non-convex, and at equilibrium $k_BT\,\kappa_i/t$ carries units of energy per squared coordinate and approaches the physical stiffness as $t\to0$. We denote the smallest and largest eigenvalues of $\kappa(x,t)$ by $\kappa_{\min}(x,t)$ and $\kappa_{\max}(x,t)$.

The score is preconditioned so that the network learns only the departure from the Gaussian score of the data. Writing $F$ for the network, the score is
\begin{equation}
s(x,t)=-\frac{x-m}{v+t}+\sqrt v\,[t(v+t)]^{-1/2}\,F\Bigl(\frac{x-m}{\sqrt{v+t}},\,\log t\Bigr),
\label{eq:precond}
\end{equation}
with $m$ the data mean and $v$ the mean per-coordinate variance. The architecture of $F$ and its input encoding appear in Supplementary Note~\sinoteest. Smooth units are needed, since DIFFIM differentiates the score and a ReLU network carries a piecewise constant Jacobian (Supplementary Fig.~\sifigone).

Optimisation proceeds with Adam \cite{kingma2015} at a learning rate of $10^{-3}$ and a cosine decay to zero, with the gradient clipped at unit norm, without averaging over late checkpoints (Supplementary Note~\sinoteest).

\subsection*{Mapping the constraint geometry}
At thermal equilibrium the density is a Boltzmann distribution, $p_0\propto e^{-U/k_BT}$, with $U$ the potential of mean force of the observed coordinates. In the limit $t\to0$ the matrix $k_BT\,S(x,t)$ approaches the Hessian of $U$, so the normalized stiffness reduces to $\kappa_i\simeq(t/k_BT)k_i$ along an eigenvector with eigenvalue $k_i$ of that Hessian.

At a given resolution $t$, the learned score was evaluated on a regular grid over the plotting window, and $U_t$ was reconstructed by solving $\nabla^2 U_t=-\nabla\!\cdot s_t$ by least squares \cite{golub2013}, which returns $-\log p_t$ up to an additive constant. Curvature $S$ was evaluated at the same grid points from the score Jacobian. Its eigenvectors define the stiff and sloppy directions, and its eigenvalues multiplied by $t$ yield $\kappa_i$. Finally, the pixels whose smallest normalized stiffness is negative are shaded as the non-convex region.

Each probe carries the two eigenvectors as double arrows whose half-length is proportional to $\sqrt{1-\kappa_i}$, red for the stiffest and purple for the sloppiest, so the length reports the spread of the possible sources in units of the blur. The arrow approaches the blur scale along a free direction and exceeds it along a non-convex direction. The probes are placed by fixed rules independent of what the map shows, and the density used to place them plays no part in the normalized stiffness. Supplementary Note~\sinotefig{} lists the placement rules, the shading limits, and the construction of the schematic in Fig.~\ref{fig:1}c.

\subsection*{A five-state configuration and curved manifolds}
Five Gaussian states sit on the vertices of a regular pentagon of circumradius $\msR$, each contributing 1,000 samples, with the long axis rotated by $36^\circ$ from one state to the next (Supplementary Note~\sinotefive). At fine resolution the radially elongated state is therefore sloppy along the radial direction and stiff along the tangential direction. Once the resolution coarsens, the states merge into a ring: the radial direction becomes the stiff constraint confining the ring, while the tangential direction becomes sloppy along it, so the stiff and sloppy directions exchange roles.

Three networks trained with different seeds were averaged, so that the map shows the typical estimate rather than the fluctuations of one training run. The exact curvature follows from the mixture formula of Supplementary Note~\sinoteest, which is evaluated at every grid point and at every $t$ and therefore provides the reference normalized stiffness values shown alongside the estimated ones. Two Gaussian states of variance $\sigma^2$ centred at $\pm a$ yield the normalized stiffness midway between them in closed form, $\kappa_{\mathrm{mid}}=t(\sigma^2+t-a^2)/(\sigma^2+t)^2$, which stays negative while $\sigma^2+t<a^2$. For data of bounded diameter $\Delta$ the landscape is convex everywhere once $t>\Delta^2/4$. A non-convex region therefore occupies a window of resolutions rather than a fixed part of the data.

Along any unit direction $u$, normalized stiffness is the quadratic form $\kappa_u=t\,u^\top S u$. It is a weighted average of the eigenvalues of $tS$ and therefore lies between the smallest and largest. Along an eigenvector it equals the corresponding eigenvalue. This projection yields the directional stiffness along a chemical coordinate or a gene direction.
Radial alignment is the mean absolute cosine between the stiff direction and the radius. It equals $1$ when that direction is radial and $2/\pi$ for random directions in the plane, so excess above $2/\pi$ tracks the onset of radial confinement as the five states merge into a ring (Supplementary Note~\sinotefive).
The manifold examples test the same normalized stiffness on data concentrated near curved manifolds. They are a noisy circle, a set of quadric surfaces and an elliptic spiral, chosen so that the constraint is smoothly curved rather than interrupted by separated states. Their exact references are dense Gaussian mixtures placed on the noiseless manifolds (Supplementary Note~\sinotefive). The normalized stiffness values at the probes follow the same pattern across resolutions (Extended Data Fig.~\ref{fig:ed2}i--l). Off the surface, the sign of the product of the two smallest normalized stiffness values agrees with the sign of the Gaussian curvature (Extended Data Fig.~\ref{fig:ed1}b). The normalized stiffness along the ring is negative inside it and not on it (Extended Data Fig.~\ref{fig:ed2}m), and the stiff direction turns from the arm normal to the envelope axis as the arms merge (Extended Data Fig.~\ref{fig:ed2}n).

\subsection*{Switch benchmark against the Fokker--Planck solution}
The toggle switch provides a numerical curvature reference for scoring the normalized stiffness point by point. It is a pair of coupled Hill equations, $\dot x_1=a/(1+x_2^n)-x_1$ and $\dot x_2=a/(1+x_1^n)-x_2$, with $a=3$, $n=2$ and additive noise of strength $\sigma=0.4$. The system contains two stable states separated by a saddle, with a non-convex band around it. The stationary Fokker--Planck equation was solved on $[0,4]^2$ with $220\times220$ nodes and zero-flux boundaries, using the Scharfetter--Gummel scheme \cite{scharfetter1969}. The scheme preserves positivity of the density and resolves the saddle region, where the density varies by orders of magnitude. We then drew $\togN$ samples from the grid density and appended $d-2$ independent coordinates $\mathcal N(0,\togSigma^2)$, for $d=2,\dots,20$ and three seeds. By construction the appended coordinates are nuisance coordinates and are irrelevant to the transition. Any change in the normalized stiffness with $d$ therefore arises from the estimator rather than the system, which isolates the effect of ambient dimension.

Reference $p_t$ is the grid density convolved with $\mathcal N(0,tI)$, completed by the curvature $1/(\togSigma^2+t)$ along the appended coordinates. The transition path is the ridge of $p_t$, the curve that follows the local maximum of the density across the saddle. Benchmark resolution is $t=\togT$, at which the saddle is non-convex from the finest scales resolved.

Two baselines are matched to DIFFIM at the same resolution. A KDE takes the bandwidth $\sqrt t$, which makes its expectation equal to $p_t$ exactly. Its curvature estimate still depends on the finite local sample. For the mixture, two full-covariance components match the number of basins, and their covariances are increased by $tI$. This provides a mixture baseline at the same observation scale. Along the path we report three numbers that separate the failure modes. The first is the balanced sign accuracy of $\kappa_{\min}$, which asks only whether the sign of the minimum curvature is recovered. The second is its root-mean-square error divided by the spread of the reference profile, which measures the error in curvature magnitude. The third is the absolute cosine between the sloppiest eigenvector and the path tangent, which asks only whether the direction is recovered. Information loss per direction follows as $\ell_i=\tfrac12(1/t-\lambda_i)$ (Supplementary Note~\sinoteexact), which assigns to each state and direction its share of the information lost as resolution coarsens.

\subsection*{Thermal spreads of the internal coordinates of alanine dipeptide}
Heavy-atom coordinates of three 250-ns trajectories, sampled every picosecond \cite{nuske2017,wehmeyer2018}, were superposed on the mean structure, giving 30 coordinates in \AA. Bonds are the minimum spanning tree of median interatomic distances, and the bond angles and the $\omega$, $\phi$ and $\psi$ torsions follow from it (Supplementary Note~\sinotemd).

One network was trained on every tenth frame, and $S$ was evaluated at 3000 frames and 18 resolutions between $10^{-4}$ and 30~\AA$^2$, within the range in which it was trained.
The normalized stiffness along a chemical coordinate is obtained by projecting $S$ onto that coordinate. For each bond or angle $q_k$ we form the unit gradient $u=\nabla q_k/|\nabla q_k|$ in the 30 Cartesian coordinates. The thermal spread of the coordinate is then $\sigma_k^2=\mathrm{Var}(q_k)/\langle|\nabla q_k|^2\rangle$, the variance of $q_k$ converted into an equivalent Cartesian displacement by the mean squared gradient. Its normalized stiffness is $\kappa_k=t\,u^\top S u$. For a torsion we convert the angular variance using the torsion tangent $T_k$, the Cartesian displacement that changes $q_k$ by one radian, giving $\sigma_k^2=\mathrm{Var}(q_k)\langle|T_k|^2\rangle$. Both spreads come from the trajectory alone.

To identify the freezing shown in Fig.~\ref{fig:3}c, we took the share of each class among the coordinates with $\sigma_k^2>t$. This share is a prediction made from the spreads alone, and the median of $d_{\mathrm{eff}}$ over frames is compared with it in Extended Data Fig.~\ref{fig:ed3}d.
Free energy on the Ramachandran plane is $-\log$ of the histogram of all frames over $(\phi,\psi)$. It is used for display and evaluation only and lies outside the score. The sloppiest direction $v_1$ is projected on the plane as $(\nabla\phi\cdot v_1,\nabla\psi\cdot v_1)$, which yields the motion of the two torsions along that direction. Projected vectors are then averaged with the sign disregarded, since a direction and its negative are the same constraint.

For Fig.~\ref{fig:3}d, $\kappa_{\min}$ of each frame at $t=0.04$~\AA$^2$ was compared with the free energy of its bin by a least-squares line. The share of convex frames was computed in bins of $2\,k_BT$. The $\kappa_{\min}$ reported at a probe is the median over its 30 nearest frames, which suppresses frame-to-frame scatter without smoothing across a basin. For the drift, displacements over a lag were averaged over the 200 nearest frames in configuration space, projected on each eigendirection of $S$ at the matching resolution, and compared in sign with the learned score along the same direction (Supplementary Note~\sinotemd).

\subsection*{Parameters and time scales from a stationary oscillator ensemble}
The non-equilibrium oscillator tests whether dynamical parameters, namely a control parameter and a spectrum of relaxation times, can be inferred from a stationary ensemble carrying a circulating probability current. The phase follows $d\theta=\omega(1-\alpha\cos\theta)\,d\tau+\sqrt{2D_\theta}\,dW$, with $\omega=2\pi$ and $D_\theta=0.02$. The factor $(1-\alpha\cos\theta)$ slows the flow near $\theta=0$, so states accumulate there and the bottleneck sharpens as $\alpha\to1$. Twenty-one fast modes follow $dz_k=-z_k/\tau_k\,d\tau+\sqrt{2D}\,dW_k$ with $D=1$. Their stationary variances $D\tau_k$ are log-spaced over two and a half decades, so the 21 values are known before DIFFIM receives any data. Each observation is $x=C(\theta)+N(\theta)z$, a curved moving frame rather than a flat coordinate plane, so the fast modes are not aligned with the axes of the observed coordinates (Supplementary Note~\sinoteosc).

Six values of $\alpha$ between 0.5 and 0.95 were simulated. For each, 5,000 oscillators were relaxed to the stationary distribution and recorded at ten successive times spaced half a period apart. Within each condition, the 50,000 states were pooled without their time order, and a separate network was trained on each condition without access to $\alpha$. The parameter $\alpha$ enters only when the stationary phase density of the model was fitted to the recovered profile (Fig.~\ref{fig:4}c).

The exact snapshot density is a continuous mixture over $\theta$ of Gaussians weighted by the stationary phase density, which provides the reference at every resolution in closed form (Supplementary Note~\sinoteosc). Integrating the tangential score at $t=0.1$ yields the log-density along the cycle, which we compared with the exact density at the same resolution, and $\alpha$ was fitted to the recovered profile. The control parameter is thus read from the shape of the density around the cycle, not from the dynamics. $D\tau_k$ is the median of $t(1-\kappa)/\kappa$ over the resolutions where $0.2<\kappa<0.8$, the range in which the harmonic law of Supplementary Note~\sinoteexact{} can be inverted. The median therefore estimates the stationary variance $D\tau_k$. To express it as a relaxation time $\tau_k$, divide by the known or independently calibrated noise intensity $D$.
The baselines were evaluated at the same resolutions as DIFFIM. Panels d--f compare DIFFIM with a 10-component GMM and KDE (Supplementary Note~\sinoteosc). A state moves towards higher density when its drift along the cycle projects positively onto the score. This sign separates motion from relaxation, the latter requiring a non-zero probability current.

\subsection*{Gene directions as coordinates of the constraint in single-cell atlases}
In single-cell atlases, each gene defines a measurement direction and a gene programme is a set of such directions read together. The DG \cite{hochgerner2018}, EG \cite{bastidasponce2019} and ZF \cite{saunders2019} atlases were analysed as log-normalized expression.

The data were standardized and reduced to 18 principal components \cite{jolliffe2016} with loadings $W$. Only genes expressed in more than 5\% of cells were retained, since sparser genes carry too few counts for their variance to be estimated. The score and the normalized stiffness are then learned and evaluated in the subspace of these components. A gene direction enters through its projection onto that subspace, $u_g$, the normalized $g$-th column of $W$.

The sampling resolution $t^\ast$ is the median over cells of the squared distance to the 20th nearest neighbour, divided by the dimension. We use $t^\ast$ as the evaluation scale for the gene and programme normalized stiffness values. Directional alignments with developmental axes are also evaluated across resolutions (Supplementary Note~\sinotesc). Networks were trained with two seeds, and $S$ was evaluated at each cell.

Along gene $g$ the normalized stiffness is $\kappa_g=t^\ast u_g^\top Su_g$, the projection of the constraint geometry at that cell onto the gene direction. Since $u_g$ is normalized, $\kappa_g$ lies between the smallest and largest eigenvalues of $t^\ast S$. We compare the medians of $\kappa_g$ over cells with zero and non-zero expression for genes expressed in 5--60\% of cells, the range in which both classes are numerous enough for a median to be meaningful. The comparison quantifies the difference in stiffness between cells with and without detected expression (Extended Data Fig.~\ref{fig:ed7}d). A marker set of a population is the 20 genes with the largest standardized mean difference between it and the other cells, and its normalized stiffness is the mean of $\kappa_g$ over these genes, so that a programme is read as the average over its members.

We call a gene clamped in a population when it is among the genes with the largest median $\kappa_g$ over the cells of that population (Fig.~\ref{fig:5}c). Candidates were drawn from annotated genes expressed in at least 20\% of the cells of at least one population, so that only genes with detected expression can be called clamped. The rows follow the lineage order, and the gene columns are clustered by their profiles across populations with the minimum-variance criterion of Ward \cite{ward1963}, so that genes with similar stiffness profiles across populations fall into the same block. An alternative selection by loading on the stiffest eigenvector of $S$ rather than by a named direction yields the same dominant modules (Supplementary Fig.~\sifigtwo{}). GO:BP enrichment of the 30 most clamped genes of each population was obtained with g:Profiler \cite{kolberg2023} with its default background and multiple-testing correction. Before enrichment, each ZF gene with a single human orthologue was replaced by that orthologue (g:Orth). This replacement merges paralogues under one name and prevents a gene with several orthologues from inflating its share of a term. Checks on local PCA and RNA velocity are described in Supplementary Note~\sinotesc.

\backmatter

\bmhead{Data and code availability}
The analysis package reproduces the results and figures (\texttt{bash run.sh compute}, then \texttt{bash run.sh figs}); the steps, outputs and run times are listed in its documentation. Molecular-dynamics trajectories are obtained through mdshare \cite{nuske2017,wehmeyer2018}; the single-cell atlases are those of refs~\cite{hochgerner2018,bastidasponce2019,saunders2019}.

\bmhead{Acknowledgements}
This research was supported by the National Natural Science Foundation of China (12675050, 12305052 and 12247104), the Research Grants Council of Hong Kong (22302723), and the Guangdong Basic and Applied Basic Research Fund (2026A1515011563). Qian-Yuan Tang acknowledges support from the Peng Huanwu Visiting Professor Program of the Institute of Theoretical Physics, Chinese Academy of Sciences.

\bmhead{Author contributions}
Weikang Wang and Qian-Yuan Tang conceptualized the study, acquired funding, and reviewed and edited the manuscript. Haoda Ren carried out the main research and developed the software. All three authors contributed to writing the manuscript.

\bmhead{Competing interests}
The authors declare no competing interests.

\bibliography{DIFFIM_refs}

\clearpage
\section*{Figures}

\clearpage
\section*{Extended Data}
\renewcommand{\figurename}{Extended Data Fig.}
\setcounter{figure}{0}
\renewcommand{\theHfigure}{ED.\arabic{figure}}

\begin{figure}[p]
\centering
\includegraphics[width=\textwidth]{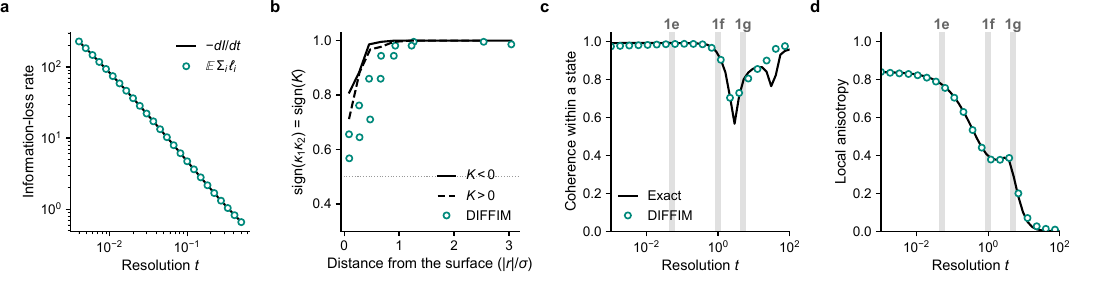}
\caption{\textbf{Exact relations and the resolution axis.}
Every panel checks a relation that is exact, so that any disagreement reflects estimation error alone.
\textbf{a}, Information lost under coarse observation, computed from the Fokker--Planck reference density (line), compared with the mean over states of the summed directional rates $\tfrac12(1/t-\lambda_i)$ (circles). The two are equal by an identity, and they agree to $\ilIdErr$\%.
\textbf{b}, Off a curved surface, the sign of the product of the two smallest normalized stiffness values against the sign of the Gaussian curvature $K$. The identity predicts agreement of the signs, which holds on either side of the surface; lines, exact; circles, DIFFIM.
\textbf{c}, Coherence of the stiff direction within each of the five states of Fig.~\ref{fig:1}. A state that is a single well carries one stiff direction throughout; coherence falls where a state is about to merge with its neighbour.
\textbf{d}, Local anisotropy across resolutions: how unequal the two curvatures of a state are, which measures how far a state is from being isotropic. Both c and d follow the resolutions of Fig.~\ref{fig:1}e--g, marked by grey bands.}
\label{fig:ed1}
\end{figure}

\begin{figure}[p]
\centering
\includegraphics[width=\textwidth]{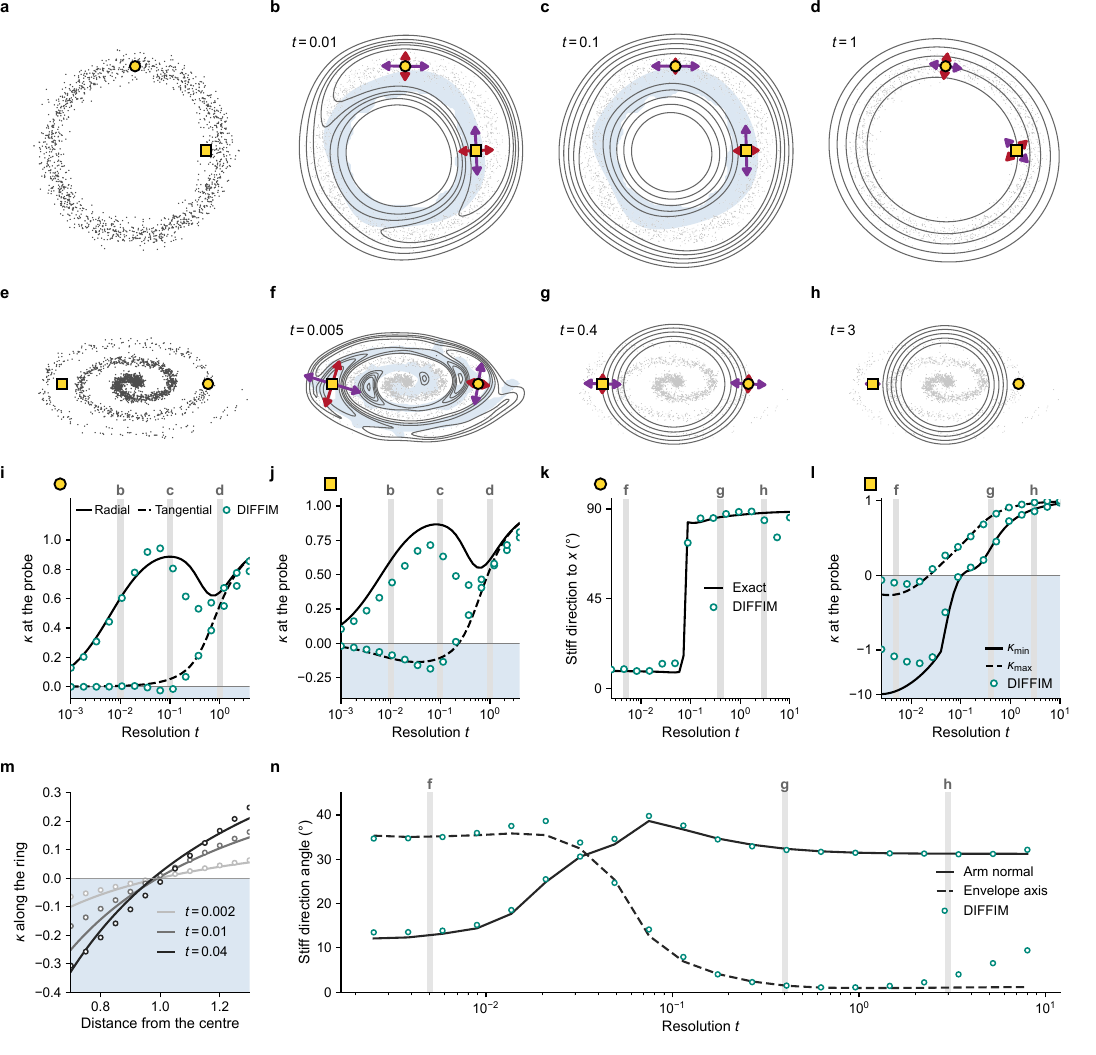}
\caption{\textbf{Constraints of manifolds.}
Two arrangements produce negative curvature, namely separated states and a bent constraint. Their location separates the two, since one falls in the gap between two parts of the data and the other on the concave side of a bent constraint.
\textbf{a--d}, A noisy ring, its samples and its maps at three resolutions. The probes sit on the ring and on its concave side, so that the two kinds of negative curvature are read at the same resolution.
\textbf{e--h}, An elliptic spiral, with the probes on one arm and between two arms. Negative curvature occurs on the concave side of an arm and across the gap between arms.
\textbf{i--l}, Directional stiffness values at those probes across resolutions.
\textbf{m}, Normalized stiffness along the ring as a function of distance from the centre, at three resolutions (light to dark grey, $t=0.002$, $0.01$ and $0.04$). Blue marks negative curvature, which lies inside the ring and not on it.
\textbf{n}, Angle of the stiff direction to the arm normal (solid) and to the envelope axis (dashed): the stiff direction turns from one to the other as the arms merge.
Lines, exact; circles, DIFFIM.}
\label{fig:ed2}
\end{figure}

\begin{figure}[p]
\centering
\includegraphics[width=\textwidth]{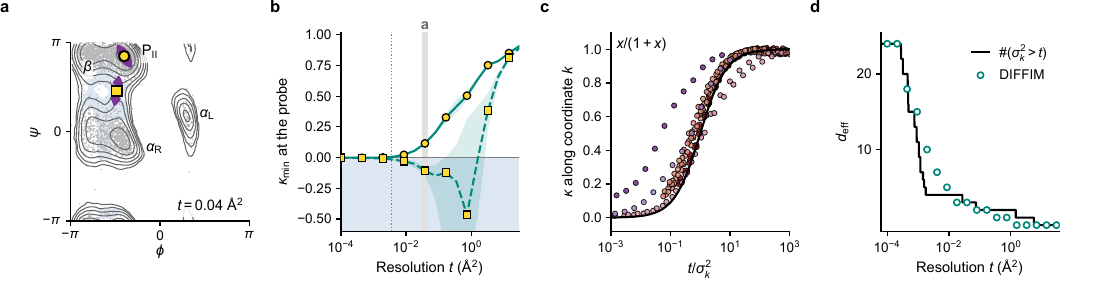}
\caption{\textbf{The equilibrium anchor and the conformational transition regions of alanine dipeptide.}
\textbf{a}, Ramachandran plane in the style of Fig.~\ref{fig:1}: free-energy contours, frames, the region where the minimum curvature is negative, and the sloppiest direction at the two probes. The non-convex region is not spread over the plane but follows the slopes and the channel between the basins.
\textbf{b}, Smallest normalized stiffness at the two probes across resolutions (median and interquartile range). The solid curve follows the probe at the free-energy minimum, which behaves as a single well, and the dashed curve the probe on the saddle, which stays negative over two decades of resolution. The dotted line marks the spacing between samples, below which curvature estimates require independent validation.
\textbf{c}, Normalized stiffness along all 24 internal coordinates against $t/\sigma_k^2$: bonds, angles and the two peptide torsions ($\omega$) collapse onto $x/(1+x)$, the law of a single well, and the backbone torsions $\phi$ and $\psi$ depart from it. Colours as in Fig.~\ref{fig:3}a. The collapse confirms the equilibrium anchor, and the departure from it marks the conformational landscape.
\textbf{d}, Number of sloppy directions $d_{\mathrm{eff}}$ (median over frames), against the number of coordinates whose thermal spread exceeds $t$. The first is measured from DIFFIM and the second follows from the trajectory alone, so agreement is a prediction rather than a fit.}
\label{fig:ed3}
\end{figure}

\begin{figure}[p]
\centering
\includegraphics[width=\textwidth]{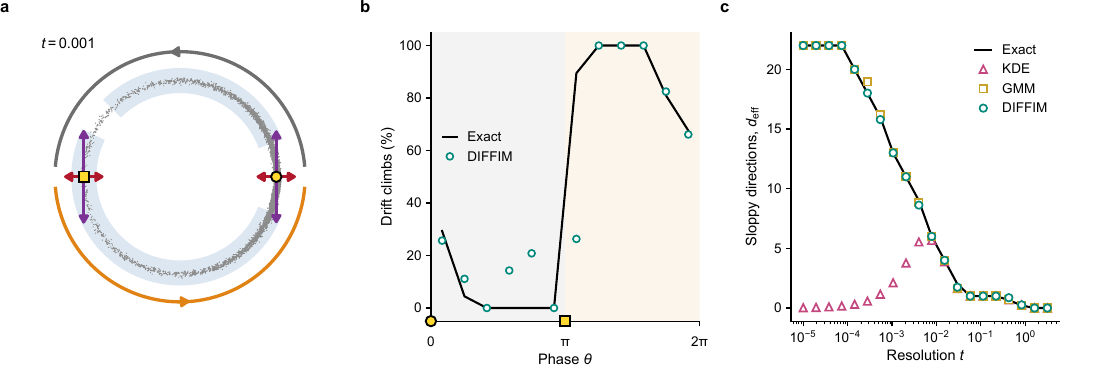}
\caption{\textbf{Flux and freezing in the oscillator.}
\textbf{a}, The snapshot in the style of Fig.~\ref{fig:1}: the arc of negative curvature (blue), the direction in which states move (outer arc; grey where a state descends the density, orange where it climbs it), and probes at the bottleneck and opposite it. The two colours on one arc are the signature of a circulating current, a feature specific to the non-equilibrium state.
\textbf{b}, Share of states whose drift points up the density gradient, around the cycle. It exceeds one half before the bottleneck and falls below it after, so motion runs against relaxation on part of the cycle.
\textbf{c}, Number of sloppy directions $d_{\mathrm{eff}}$ across resolutions: the 21 fast modes freeze one by one, in the order of their relaxation times.}
\label{fig:ed4}
\end{figure}

\begin{figure}[p]
\centering
\includegraphics[width=\textwidth]{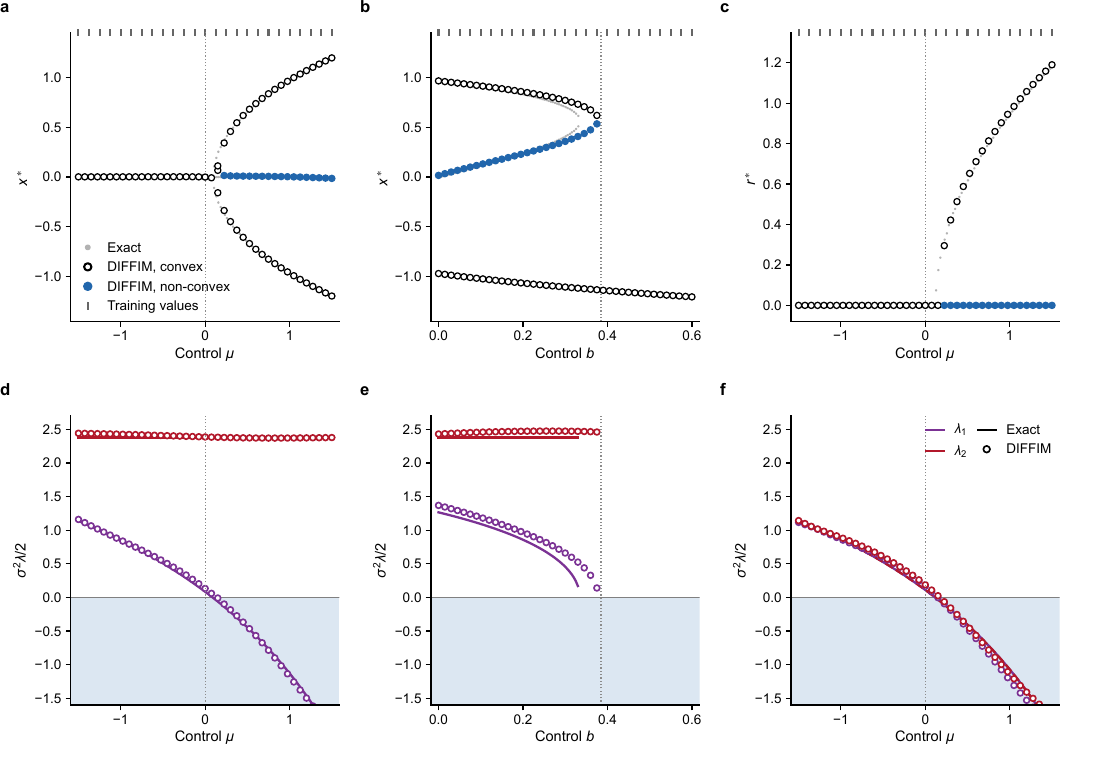}
\caption{\textbf{Softening at three bifurcations.} Pitchfork, saddle-node and Hopf normal forms with noise; one network per model, conditioned on the control parameter, so that the frames in which a direction softens can be read against the parameter that causes it.
\textbf{a--c}, Stationary points of the blurred density against the control parameter. Grey, exact; open circles, DIFFIM where the point is convex; blue, where it is non-convex. Every third evaluated value is shown, and the ticks mark the training values, so that the panels also show that the network is interpolating rather than extrapolating.
\textbf{d--f}, The two smallest curvatures at the tracked stationary point, scaled as $\sigma^2\lambda_i/2$, which is the curvature $V''$ of the potential itself and is proportional to the normalized stiffness values $\kappa_i=t\lambda_i$ at the fixed resolution $t=\bifT$. A pitchfork or saddle-node instability softens one direction, which is what a snapshot would show as one sloppy direction about to turn non-convex; a Hopf instability softens a pair, a pattern that requires two directions to resolve. Lines, exact; circles, DIFFIM; dotted, the bifurcation point.}
\label{fig:ed5}
\end{figure}

\begin{figure}[p]
\centering
\includegraphics[width=\textwidth]{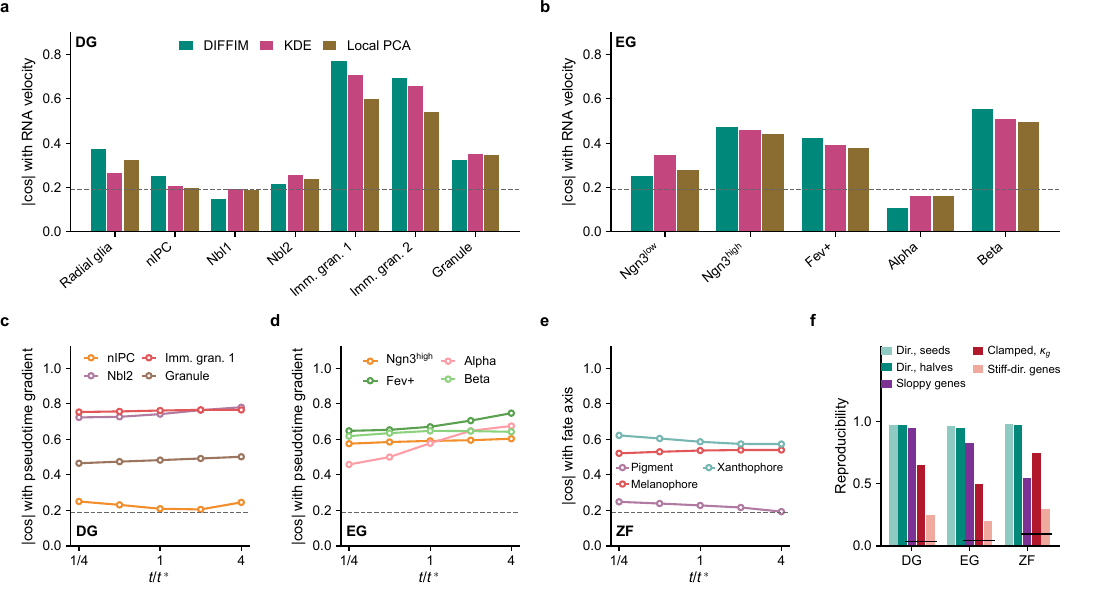}
\caption{\textbf{The sloppiest axis aligns with developmental directions.}
Panels a--e compare a direction that DIFFIM reads from the snapshot with a direction obtained independently of it, providing an independent validation rather than a goodness-of-fit check.
\textbf{a, b}, Alignment of RNA velocity, estimated from spliced and unspliced transcripts, with the sloppiest direction of DIFFIM, with that of a kernel density estimate and with the leading eigenvector of a local covariance matrix. The dashed line is the alignment expected for unrelated directions, so a value must be read against it rather than against zero.
\textbf{c--e}, Alignment of the sloppiest direction with an independently defined direction of change (the local pseudotime gradient for DG and EG, the axis between terminal fates for ZF) across resolutions: the agreement holds over a range of resolutions rather than at one chosen scale.
\textbf{f}, Reproducibility between networks trained with different seeds and between networks trained on disjoint halves of the cells: the sloppiest direction, and the top 20 genes selected by the sloppy direction, by the gene-level normalized stiffness and by the stiffest direction. Black ticks mark chance overlap.}
\label{fig:ed6}
\end{figure}

\begin{figure}[p]
\centering
\includegraphics[width=\textwidth]{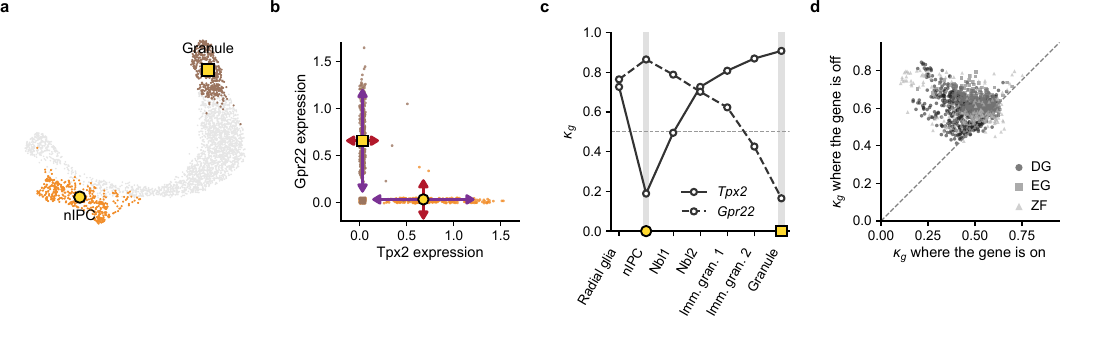}
\caption{\textbf{Genes with zero detected expression are stiff.}
Median directional stiffness is higher in cells with zero detected expression than in cells with detected expression, for 80--92\% of the genes analysed in each atlas. The asymmetry persists when exact zeros are perturbed by small random noise before standardization (Supplementary Note~\sinotesc).
\textbf{a}, Dentate gyrus: intermediate progenitors (circle) and granule cells (square). Population colours in a and b follow Fig.~\ref{fig:5}a.
\textbf{b}, The two populations in the plane of \textit{Tpx2}, a cell-cycle gene, and \textit{Gpr22}, a granule-cell gene, with the stiff and sloppy directions along the two genes. The progenitors are free along the first and clamped along the second; the granule cells are the mirror image.
\textbf{c}, Directional stiffness values along the two genes through the lineage: each shows low stiffness while its programme is active and high stiffness where detected expression falls to zero.
\textbf{d}, Each point is a gene with detectable expression in 5--60\% of cells in the corresponding atlas. The axes compare median $\kappa_g$ in cells with detected expression (horizontal) and cells with zero detected expression (vertical). Points above the diagonal indicate higher stiffness in the latter group, as observed for 80--92\% of the genes analysed in each atlas.}
\label{fig:ed7}
\end{figure}

\begin{figure}[p]
\centering
\includegraphics[width=\textwidth]{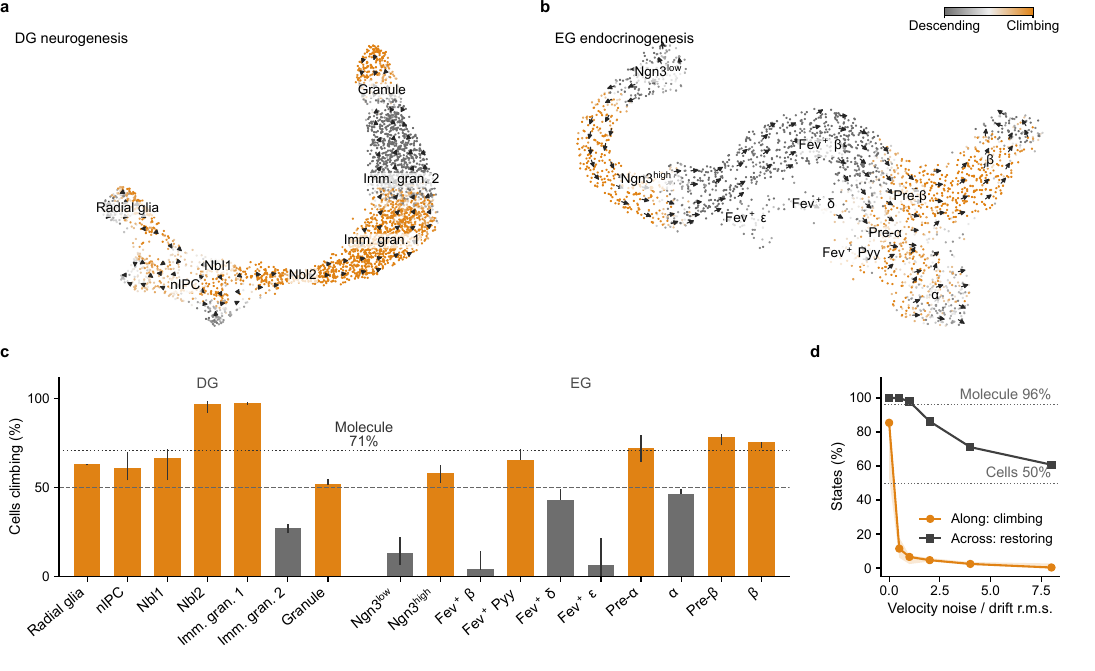}
\caption{\textbf{RNA velocity on the measured landscape.}
A permitted direction can carry motion either up or down the density gradient, so the direction of motion and the constraint on it are distinct quantities. The figure asks whether the two can be told apart in data.
\textbf{a, b}, For each cell, the share of its neighbours whose velocity points up (orange) or down (grey) the density gradient along the sloppiest direction; arrows show RNA velocity averaged on a grid. Both colours occur in the same population, which is why a sloppy direction cannot be interpreted as a direction of motion.
\textbf{c}, Share of climbing cells per population. The whiskers span $t^\ast/2$ to $2t^\ast$, so that the sign of the trend in each population is not an artefact of the one resolution chosen; the dashed line is an even split, and the dotted line is the value measured in the molecule.
\textbf{d}, Oscillator: velocity noise erases the climbing contrast along the cycle but only partly the restoring component across it. Dotted, the restoring share measured in the molecule (molecular dynamics) and in the cells (RNA velocity).}
\label{fig:ed8}
\end{figure}

\end{document}

%% file: numbers.tex
\newcommand{\msR}{3.40}
\newcommand{\togN}{8000}
\newcommand{\togSigma}{0.4}
\newcommand{\togT}{0.04}
\newcommand{\bifT}{0.03}

\newcommand{\ilIdErr}{0.2}

\newcommand{\togDstar}{9}
\newcommand{\mdDecR}{-0.34}
\newcommand{\mdDecLogP}{-84}
\newcommand{\oscRecErrDiffim}{1}

\newcommand{\oscAlphaErrRelMed}{2.6}
\newcommand{\togSignDiffimLow}{91}
\newcommand{\togSignDiffimHigh}{95}
\newcommand{\togSignKdeLow}{95}
\newcommand{\togSignKdeChance}{50}
\newcommand{\togSignGmm}{73}

\newcommand{\mdNegBasin}{9}
\newcommand{\mdNegSlope}{41}

\newcommand{\oscRatioKdeWorst}{174}
\newcommand{\oscRatioDiffimWorst}{1.1}
\newcommand{\oscPhaseCorrOne}{0.998}
\newcommand{\oscPhaseCorrTwo}{0.999}
\newcommand{\oscTanKappaLow}{0}
\newcommand{\oscTanKappaHigh}{0.89}
\newcommand{\oscDeffMax}{22}
\newcommand{\oscDeffMin}{0}